\documentclass[aps,pre,reprint,preprintnumbers,amsmath,
amssymb,superscriptaddress,floatfix]{revtex4-2}
\usepackage{graphicx}% Include figure files
\usepackage{dcolumn}% Align table columns on decimal point
\usepackage{bm}% bold math
\usepackage{subfigure}
\usepackage{multirow}
\usepackage{amsmath}
\usepackage{color,soul}
\usepackage{xcolor}
\begin{document}
\title{Topological Phase Slips Destroy Long-Range Order in an XY Model \\ with Phase-Conserved Noise}

%\author{To be determined}
\author{Zhu-Qin Li}
%\thanks{These authors contributed equally.}
\affiliation{National Laboratory of Solid State Microstructures,  Nanjing University,  Nanjing 210093, China}
\affiliation{Collaborative Innovation Center of Advanced Microstructures and School of Physics,  Nanjing University,  Nanjing 210093, China}

\author{Yu-Qiang Ma}
\email{myqiang@nju.edu.cn}
\affiliation{National Laboratory of Solid State Microstructures,  Nanjing University,  Nanjing 210093, China}
\affiliation{Collaborative Innovation Center of Advanced Microstructures and School of Physics,  Nanjing University,  Nanjing 210093, China}
\affiliation{Jiangsu Physical Science Research Center, Nanjing 210093, China}
\affiliation{Hefei National Laboratory, Shanghai 201315, China}

\author{Qun-Li Lei}
\email{lql@nju.edu.cn}
\affiliation{National Laboratory of Solid State Microstructures,  Nanjing University,  Nanjing 210093, China}
\affiliation{Collaborative Innovation Center of Advanced Microstructures and School of Physics,  Nanjing University,  Nanjing 210093, China}
\affiliation{Jiangsu Physical Science Research Center, Nanjing 210093, China}

\begin{abstract}
We investigate a two-dimensional XY model driven by phase-conserved noise arising from fluctuating Dzyaloshinskii--Moriya (DM) interactions. While linear fluctuation theory predicts that phase conservation suppresses long-wavelength Goldstone fluctuations and stabilizes long-range order (LRO), we find that true LRO is absent at any nonzero noise strength in the thermodynamic limit. More explicitly, the model exhibits a Berezinskii--Kosterlitz--Thouless (BKT) transition from disorder to quasi-long-range order (QLRO) at finite noise strengths, together with an additional QLRO-to-LRO crossover which shifts to zero noise logarithmically with increasing system size. We trace the instability of LRO to localized, nonperturbative, non-Goldstone excitations in which vortices encircle lattice sites and induce $2\pi$ phase slips. These excitations act as an effective non-conserved noise, resulting in Arrhenius-activated orientation diffusion of global order, which destroys LRO. An effective field theory is proposed to quantitatively capture the behaviors of the system, highlighting the decisive role of topological nonperturbative effects in compact nonequilibrium systems.
\end{abstract}
\maketitle

\section{Introduction} The Mermin--Wagner theorem forbids spontaneous breaking of continuous symmetries at finite temperature in two-dimensional equilibrium systems with short-range interactions~\cite{mermin1966absence,mermin1967absence,zhu2026two}. In the equilibrium XY model, long-wavelength Goldstone modes produce logarithmically divergent phase fluctuations that destroy long-range order (LRO)~\cite{drouin2022kosterlitz}. Below the Berezinskii--Kosterlitz--Thouless (BKT) transition, vortices and antivortices bind into pairs, and correlations decay algebraically, giving rise to quasi-long-range order (QLRO)~\cite{berezinskii1971destruction,kosterlitz1973ordering,kosterlitz1974critical,kosterlitz2016kosterlitz,drouin2022kosterlitz,song2025phase}. Previous studies have shown that long-range interactions or discrete symmetries can circumvent the Mermin--Wagner theorem, allowing for true LRO~\cite{bruno2001absence,cescatti2019analysis,giachetti2021berezinskii,xiao2025two,yao2025nonclassical,walther2026persistence,lapilli2006universality,baek2009true,tuan2022binder}. Recently, coupling to critical fluctuations has been shown
to enhance orientational order and even stabilize anisotropic
LRO in quasi-two-dimensional XY systems with strictly short-range
interactions~\cite{hu2021extraordinary,hu2026long}.

Nonequilibrium dynamics can qualitatively alter the
phase behaviors and stability of LRO in two dimensions spin systems. For example, self-propulsion can stabilize LRO by suppressing long-wavelength fluctuations through advection, as in the Toner--Tu description of Vicsek flocks~\cite{vicsek1995novel,vicsek2012collective,toner2012birth,ginelli2016physics,chate2020dry,duan2021breakdown,toner1995long,toner1998flocks,toner2005hydrodynamics,jentsch2026true,duan2026phase}. Similar collective ordering behavior has also been observed in     
mobile Kuramoto models with coupling between oscillator
phases and particle motion~\cite{levis2019activity,lu2026swarming}.
Even in the absence of such coupling, mobility can
qualitatively alter the synchronization transition in
heterogeneous Kuramoto models, driving the system from
disorder to QLRO~\cite{rouzaire2025activity}.
Furthermore, superdiffusive transport can stabilize
true LRO in mobile XY models~\cite{grossmann2016superdiffusion}. In lattice spin systems, nonreciprocal vision-cone
interactions can also produce metastable
LRO~\cite{dadhichi2020nonmutual,loos2023long,rouzaire2025nonreciprocal,bandini2025xy,dopierala2025inescapable,popli2025ordering}.
Moreover, self-rotation, quenched disorder,
and persistent noise can substantially alter orientational fluctuations and defect
dynamics~\cite{deng2014randombond,rouzaire2021defect,rouzaire2022dynamics,shi2026xy,wu2026synchronization}.

Imposing a conservation law on the noise offers another route to order. In particle systems, center-of-mass-conserving noise suppresses long-wavelength density fluctuations and can stabilize translational LRO~\cite{hexner2017noise,lei2019nonequilibrium,lei2019hydrodynamics,galliano2023two,ikeda2024continuous,ikeda2024harmonic,kuroda2025long,keta2025long,liu2025hyperuniform}. Replacing the displacement field with the spin phase $\theta$ suggests an analogous linear equation for dynamics driven by phase-conserved noise,
\begin{equation}
    \partial_t\theta=\kappa \nabla^2\theta
    +\nabla\cdot\boldsymbol{\xi}, \label{CMC}
\end{equation}
which predicts a flat phase spectrum, $\langle|\theta_{\mathbf q}|^2\rangle\sim\mathrm{const}$, and true LRO in two dimensions, $M=|\langle e^{i\theta}\rangle|>0$. However, the stability of true LRO and the phase behavior in two-dimensional compact nonequilibrium systems driven by phase-conserved noise remain fundamental open questions~\cite{sieberer2016lattice,wachtel2016electrodynamic,diessel2025stabilization,huang2026far}.

We address this question in a two-dimensional XY model driven by phase-conserved noise. As the noise strength decreases, we observe a BKT transition from disorder to QLRO, followed in finite systems by a crossover to LRO. Only the crossover shifts toward zero noise as the system grows. We attribute this behavior to rare, nonperturbative, non-Goldstone excitations in which vortices encircle lattice sites and induce $2\pi$ phase slips. Incorporating these excitations into the linear theory explains both the Arrhenius-activated diffusion of the global orientation and the absence of LRO. This finding deepens our understanding of the topological nonperturbative effects on phase transitions.

\begin{figure}[!htbp]
\centering
\begin{minipage}{\columnwidth}
\centering
\includegraphics[width=\linewidth]{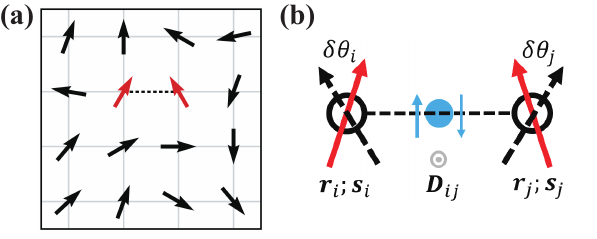}
\caption{A two-dimensional XY model with fluctuating DM interactions. (a) Planar spins on a square lattice interact with their four nearest neighbors. (b) Fluctuations in the position of the auxiliary atom about the bond midpoint generate a fluctuating out-of-plane DM vector $\mathbf{D}_{ij}$. The resulting angular displacements of the two spins are equal in magnitude and opposite in sign, $\delta\theta_i=-\delta\theta_j$.}
\label{DMI}
\end{minipage}
\end{figure}

\section{Model} 
We consider $N=(L/a)^2$ spins on a periodic square lattice of spacing $a=1$ and linear size $L$ (Fig.~\ref{DMI}(a)). Each spin $\mathbf{s}_i=(\cos\theta_i,\sin\theta_i)$
interacts with its nearest neighbors through ferromagnetic
exchange of strength $J$ and a fluctuating DM interaction~\cite{moriya1960anisotropic,dzyaloshinskii1964theory,liu2006generalized,eremin2008dynamical}. The instantaneous Hamiltonian is
\begin{equation}
H(t)=\tfrac12\sum_i\sum_{j\in\mathcal N(i)}
\bigl[-J\mathbf s_i\cdot\mathbf s_j+
\mathbf D_{ij}(t)\cdot(\mathbf s_i\times\mathbf s_j)\bigr],
\end{equation}
where $\mathcal N(i)$ denotes the four nearest neighbors of site $i$. We take the out-of-plane component of the DM vector to be
$D_{ij}(t) =\sqrt{2T} \eta_{ij}(t)$,
where $T$ is the effective temperature or noise strength. The Gaussian white noise at each bond is antisymmetric, $\eta_{ij}(t)=-\eta_{ji}(t)$, and satisfies
$\langle\eta_{ij}(t)\rangle=0$ and
$\langle\eta_{ij}(t)\eta_{kl}(t')\rangle
=(\delta_{ik}\delta_{jl}-\delta_{il}\delta_{jk})\delta(t-t')$.
Here, we use the right-handed convention. Microscopically, fluctuations in $D_{ij}(t)$ can arise from random vibrations of the auxiliary atom (Fig.~\ref{DMI}(b))~\cite{moriya1960anisotropic,dzyaloshinskii1964theory,liu2006generalized,eremin2008dynamical}.

In the absence of additional thermal noise, the torque $-\partial H/\partial\theta_i$ gives the overdamped equation of motion for spin $i$,
\begin{equation}
\medmuskip=1mu\thickmuskip=2mu\thinmuskip=1.5mu \partial_t\theta_i=\sum_{\makebox[1.5em][c]{$\scriptstyle j\in\mathcal N(i)$}}
\bigl[J\sin(\theta_j-\theta_i)+\sqrt{2T}\eta_{ij}(t)\cos(\theta_j-\theta_i)\bigr].
\label{Model}
\end{equation}
The equal and opposite torques on each bond conserve the total unwrapped phase,
$\sum_i d \tilde \theta_i=0$.
However, the sum of the wrapped phases can still change by multiples of $2\pi$ because of compactness. At weak noise, neighboring spins are nearly aligned, so $\cos(\theta_j-\theta_i)\simeq 1$ and Eq.~\eqref{Model} reduces to an additive phase-conserved noise model 
\begin{equation}
\partial_t\theta_i
=J\sum_{j\in\mathcal N(i)}\sin(\theta_j-\theta_i)
+\sqrt{2T}\sum_{j\in\mathcal N(i)}\eta_{ij}(t).
\label{eq:additive_model}
\end{equation}
The simulation details can be found in Sec.~S1 of the Supplementary Materials (SM).

\begin{figure*}[!t]
\centering
\includegraphics[width=\textwidth]{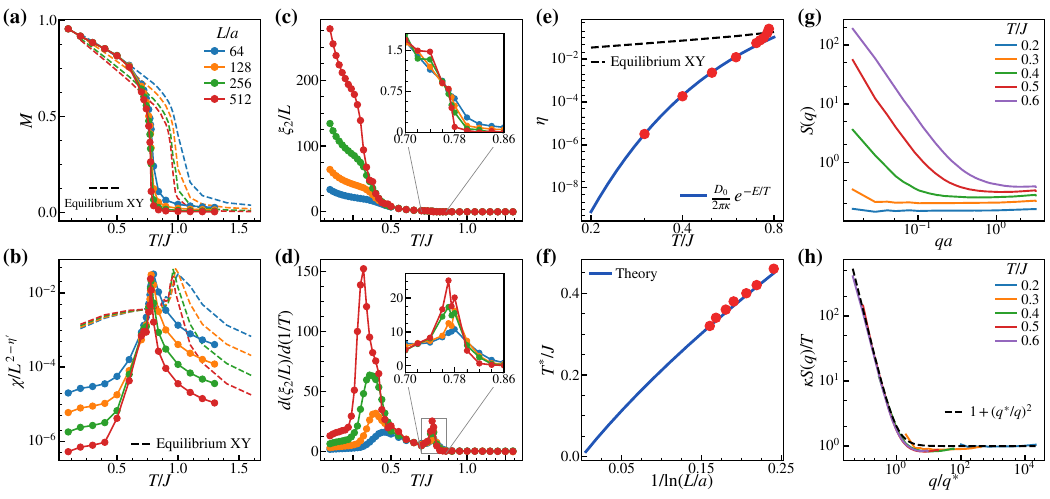}
\caption{BKT transition and QLRO-to-LRO crossover.
(a--d) Mean magnetization $\langle M\rangle$ (a), rescaled susceptibility $\chi/L^{2-\eta'}$ with $\eta'=1/4$ (b), reduced second-moment correlation length $\xi_2/L$ (c), and its derivative with respect to $1/T$ (d) as functions of noise strength for different system sizes. The high-noise peak in the inset of (d) is associated with the BKT transition. The low-noise peak marks the crossover from QLRO to LRO.
(e) Correlation decay exponent $\eta$ as a function of noise strength on a log-log scale. The blue curve shows the theoretical prediction for $\eta(T)$ with $D_0\simeq283.78J$, $E\simeq4.98J$, and $\kappa\simeq1.3J$.
(f) Crossover noise strength $T^*(L)$ estimated from the low-noise peak in (d). The blue curve shows the theoretical prediction from the crossover condition $\ell^*(T^*)=L$ using the same $D_0$ and $E$ as in (e).
(g,h) Static spin structure factor $S(q)$ (g) and its rescaled form $\kappa S(q)/T$ (h) for different noise strengths. The dashed line in (h) shows the theoretical prediction with the same $\kappa$ as in (e).
In panels (a), (b), and (e), the dashed curves denote the equilibrium XY reference.}
\label{fig:ordering}
\end{figure*}

\section{BKT transition and QLRO--LRO crossover} To study the phase transition behavior, we measure the mean magnetization
$\langle M\rangle= \left\langle\left| \frac{1}{N}\sum_i\mathbf s_i \right|\right\rangle$, where angle brackets denote steady-state averages. As $T$ decreases from disordered phase, $\langle M\rangle$ rises rapidly (Fig.~\ref{fig:ordering}(a)). We characterize fluctuations in $M$ by the susceptibility
$\chi=\frac{L^2}{T} \left(\langle M^2\rangle-\langle M\rangle^2\right)$ and find that the height of the pronounced susceptibility peak in Fig.~\ref{fig:ordering}(b) scales as $\chi_{\max}\sim L^{2-\eta'}$ with $\eta'=1/4$, which is consistent with the BKT scenario. We also measure the spin-spin correlation function
$g(r)=\langle\mathbf s_i\cdot\mathbf s_j\rangle =\langle\cos(\theta_i-\theta_j)\rangle$ with $r=|\mathbf r_i-\mathbf r_j|$ and find that correlations decay exponentially in the disordered phase and algebraically, $g(r)\sim r^{-\eta(T)}$, in the ordered regime (Figs.~S1(a,b)). The measured $\eta(T)$ (Fig.~\ref{fig:ordering}(e)) satisfies the BKT criterion $\eta(T_{\rm BKT})=1/4$ at $T\simeq0.756J$, consistent with the susceptibility scaling.
 
At lower noise strengths, however, $\chi$ varies little with system size, whereas the equilibrium susceptibility grows nearly quadratically with $L$. Moreover, $\eta(T)$ decreases exponentially in $1/T$, in contrast to its linear dependence on $T$ in the low-temperature equilibrium XY model. This substantially enhanced orientational order seems to suggest the existence of LRO in the low-temperature regime (Figs.~\ref{fig:ordering}(a,b)).

To address this question, we calculate the second-moment correlation length, which compares the spectral weights of the uniform mode and the lowest nonzero modes~\cite{tuan2022binder,yao2025nonclassical,xiao2025two,bandini2025xy},
\begin{equation}
\xi_2=
\frac{a}{2\sin(\pi a/L)}
\sqrt{\frac{\langle M^2\rangle}
{\langle M_{\min}^2\rangle}-1},
\label{eq:xi2}
\end{equation}
where $
M_{\min}^2=
\frac{1}{2}\left(
|\mathbf M_{\mathbf q_x}|^2+
|\mathbf M_{\mathbf q_y}|^2
\right)
$ is averaged over the two lowest axial wave vectors,
$\mathbf q_x=(2\pi/L,0)$ and $\mathbf q_y=(0,2\pi/L)$,
and
$\mathbf M_{\mathbf q}
=\frac{1}{N}\sum_{j=1}^{N}
e^{i\mathbf q\cdot\mathbf r_j}\mathbf s_j$
is the Fourier component of the magnetization, with
$M=|\mathbf M_{\mathbf 0}|$. The finite-size scaling of the reduced correlation length $\xi_2/L$ distinguishes the three regimes,
\begin{equation}
\frac{\xi_2}{L}\sim
\begin{cases}
0, & \text{disordered phase},\\
\rm{const}, & \text{QLRO phase},\\
L/a, & \text{LRO phase}.
\end{cases}
\label{eq:xi2_scaling}
\end{equation}
Unlike the equilibrium XY model, $\xi_2/L$ rises sharply at weak noise (Fig.~\ref{fig:ordering}(c)) and its derivative with respect to $1/T$ develops a second peak that diverges with system size (Fig.~\ref{fig:ordering}(d)). These results appear to support again the existence of LRO in the low-temperature regime. However, the characteristic temperature at the second peak decreases to zero approximately linearly with \(1/\ln(L/a)\) in the thermodynamic limit (Fig.~\ref{fig:ordering}(f)), suggesting a crossover from QLRO to LRO at zero temperature.

To further explore the above issue, we measure the static spin structure factor $S(\mathbf q)=N\left\langle|\mathbf M_{\mathbf q}|^2\right\rangle$. The structure factor crosses from a plateau at intermediate wave numbers to an approximate $q^{-2}$ divergence at small $q$ (Fig.~\ref{fig:ordering}(g)). This indicates that additional long-wavelength fluctuations destroy true LRO at large scales despite the suppression of Goldstone-mode fluctuations by phase-conserved noise.

\section{Phase slips induced by vortex encircling} 
\begin{figure*}[!t]
\centering
\includegraphics[width=\textwidth]{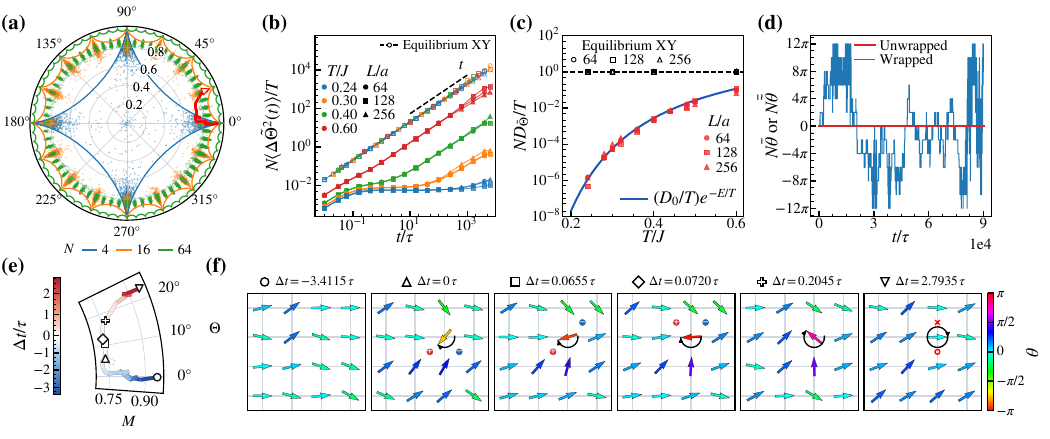}
\caption{Vortex-induced phase slips and global orientational diffusion.
(a) Distribution of $Me^{i\Theta}$ for $N=4$, $16$, and $64$. Points show simulation data, and solid lines show the boundaries given by Eq.~\eqref{eq:hypocycloid}. The black dashed curve traces a phase slip for $N=16$.
(b,c) Mean-square angular displacement (b) and orientational diffusion coefficient (c), both multiplied by $N/T$. Colors in (b) indicate $T$ and symbol shapes in (b,c) indicate $L/a$. Open symbols denote equilibrium XY data. The dashed line in (b) shows diffusive scaling. The blue curve in (c) shows the theoretical prediction of Eq.~\eqref{eq:D} with $D_0\simeq283.78J$ and $E\simeq4.98J$.
(d) Time traces of the sums of unwrapped and wrapped phases, with $\theta\in(-\pi,\pi]$.
(e) Enlarged view of the black dashed trajectory in (a). Colors indicate the time $\Delta t$ relative to pair creation.
(f) Corresponding spin configurations. Colored arrows show spin orientations and curved arrows mark the clockwise slip. Red $+$ and blue $-$ symbols denote vortices and antivortices, respectively. The red circle and cross mark pair creation and annihilation, respectively.
The data in (a) and (d--f) are for $T=0.335J$.}
\label{fig:winding}
\end{figure*}

To probe the dynamical origin of the long-wavelength fluctuations, we track the orientation $\Theta(t)$ of the global order parameter,
 \begin{equation}
 Z(t)=M(t)e^{i\Theta(t)}=\frac{1}{N} \sum_i e^{i\theta_i(t)}.
 \label{eq:global_orientation}
 \end{equation}
We find that the orientation exhibits strongly intermittent dynamics reminiscent of glassy behavior (Figs.~\ref{fig:winding}(a,e)). Using the continuously unwrapped angle $\widetilde\Theta(t)$, we compute the mean-square angular displacement (MSAD), $\langle\Delta\widetilde\Theta^2(t)\rangle
=\langle[\widetilde\Theta(t_0+t)-\widetilde\Theta(t_0)]^2\rangle_{t_0}$, and the corresponding diffusion coefficient, $D_{\widetilde\Theta}
=\lim_{t\to\infty}\langle\Delta\widetilde\Theta^2(t)\rangle/(2t)$.
As $T$ decreases, the MSAD departs from the equilibrium XY prediction $\langle\Delta\widetilde\Theta^2(t)\rangle=2Tt/N$ and develops an increasingly long plateau (Fig.~\ref{fig:winding}(b)). This orientational caging reflects the suppression of the global Goldstone mode. At long times, the orientation diffuses, and the diffusion coefficient follows an Arrhenius law (see Fig.~\ref{fig:winding}(c) and Eq.~\eqref{eq:D}).

This orientational diffusion also exhibits a distinctive 
geometric feature, i.e., the distribution of the complex order 
parameter $Z(t)$ displays an $N$-fold rotational symmetry 
(Fig.~\ref{fig:winding}(a)). This symmetry can be understood 
from the interplay between phase conservation and compactness. The unwrapped and wrapped phases are related by 
$\tilde{\theta}_i=\theta_i+2\pi n_i$, with $n_i\in\mathbb{Z}$. 
Without loss of generality, we set the initial mean unwrapped
phase to $\theta_0=0$. Phase conservation implies that the sum
of the unwrapped phases remains zero,
$N\bar{\tilde{\theta}}=\sum_i\tilde{\theta}_i=0$,
while the sum of the wrapped phases can take an integer multiple
of $2\pi$,
$N\bar{\theta}=\sum_i\theta_i=2k\pi$,
where $k=-\sum_i n_i\in\mathbb{Z}$.
As shown in Fig.~\ref{fig:winding}(d), the sum of the wrapped phases can change in
discrete steps of $2\pi$, whereas the sum of the unwrapped
phases remains constant. The above conservation constraint confines the complex order parameter in Eq.~\eqref{eq:global_orientation} to a region bounded by an $N$-cusped hypocycloid (see Sec.~S3),
\begin{equation}
\gamma(\phi)=
\left[
\frac{N-1}{N}e^{i\phi}
+\frac{1}{N}e^{-i(N-1)\phi}
\right],
\label{eq:hypocycloid}
\end{equation}
in agreement with our simulations (Fig.~\ref{fig:winding}(a)). Each cusp corresponds to a perfectly aligned configuration. Along the boundary, $N-1$ spins rotate collectively by $\phi$, while the remaining spin rotates by $-(N-1)\phi$. Thus, moving between adjacent cusps corresponds to a local $2\pi$ phase slip accompanied by a global rotation of $2\pi/N$.

Fig.~\ref{fig:winding}(e) shows a representative trajectory between adjacent cusps for $N=16$ at $T=0.335J$. The corresponding spin configurations (Fig.~\ref{fig:winding}(f)) reveal the microscopic origin of this slip. Using winding numbers to define topological defects (see Sec.~S4 for details), we can see that a vortex-antivortex pair forms on adjacent plaquettes, encircles a single site, and annihilates on the opposite side (Fig.~\ref{fig:winding}(f)). In fact, the total relative phase slip is proportional to the signed area enclosed by the vortex-antivortex trajectories (see Sec.~S4 and Fig.~S2(b-c)), analogous to the area dependence of the vortex Berry phase in two-dimensional superfluids~\cite{haldane1985quantum,tanaka2015short}. As the local phase slip relaxes diffusively under phase conservation, the global order parameter consequently rotates by approximately $2\pi/N$ in the opposite direction.

\section{Effective theory} 
We assume that local encircling events occur independently at a rate of $\gamma(T)=\gamma_0e^{-E/T}$ per site, with an attempt frequency $\gamma_0$ and a finite activation barrier $E$~\cite{kosterlitz1973ordering}. Each event rotates the order parameter by approximately $2\pi/N$ in either direction with equal probability. The resulting unbiased random walk induces a diffusion coefficient
\begin{equation}
D_{\widetilde\Theta}=\tfrac12 N\gamma(T)(2\pi/N)^2
=(D_0/N)e^{-E/T}.
\label{eq:D}
\end{equation}
where $D_0=2\pi^2\gamma_0$. This accounts for the Arrhenius law and $N^{-1}$ scaling in Fig.~\ref{fig:winding}(c). Fitting the diffusion data gives $D_0\simeq283.78J$ and $E\simeq4.98J$.
 
Considering the existence of this phase slip excitation and orientational diffusion, the linear continuum dynamics of the coarse-grained orientation field Eq.~\eqref{CMC} should actually contain additional non-conserved noise terms, 
\begin{equation}
\partial_t\theta
=\kappa\nabla^2\theta
+\sqrt{2T}\,\nabla\cdot\boldsymbol{\eta}
+\sqrt{2D(T)}\,\xi,
\label{eq:effective_dynamics}
\end{equation}
where $\kappa$ is the phase diffusivity. Under periodic boundary conditions, the spatial mean of $\theta$ has a diffusion coefficient of $D(T)/N$. Identifying this mean with the unwrapped global orientation in the coherent regime gives
$D(T)=ND_{\widetilde\Theta}(T)=D_0e^{-E/T}$.
In Fourier space, a mode with wave number $q$ relaxes at a rate of $\kappa q^2$ and receives noise power $2Tq^2+2D(T)$. Its phase structure factor is therefore
\begin{equation}
S_\theta(\mathbf q)
=\frac{1}{N}\left\langle
\left|\sum_j e^{i\mathbf q\cdot\mathbf r_j}
\delta\theta_j\right|^2
\right\rangle  = \frac{T}{\kappa}+\frac{D(T)}{\kappa q^2}.
\label{eq:two-noise-spectrum}
\end{equation}
Here $\delta\theta_j=\theta_j-\theta_0$ is the phase fluctuation about a uniform reference orientation $\theta_0$.
At weak noise, the spin structure factor satisfies
$S(q)\simeq S_\theta(q)$ for $q\ne0$, giving the scaling form
\begin{equation}
\frac{\kappa S(q)}{T}
\simeq 1+\left(\frac{q^*}{q}\right)^2,
\label{eq:spectrum_collapse}
\end{equation}
where $q^*=\sqrt{D(T)/T}$ denotes that the two contributions in Eq.~\eqref{eq:two-noise-spectrum} are equal. Using $D_0$ and $E$ from the diffusion fit (Fig.~\ref{fig:winding}(c)), we obtain the collapse in Fig.~\ref{fig:ordering}(h) with a fitted $\kappa=1.3J$. For $q\gg q^*$, the conserved noise dominates and gives rise to a plateau in $S(q)$. For $q\ll q^*$, the non-conserved noise dominates. This defines a crossover length for fixed $T$
\begin{equation}
\ell^*(T)=2\pi a/q^*=2\pi a\sqrt{T/D_0}\,e^{E/(2T)},
\end{equation}
below which $\xi_2/L$ exhibits LRO-like behavior. In other words, the smallest accessible wave number reaches $q^*$ when $\ell^*(T^*)=L$ in finite systems, giving the implicit relation about crossover temperature
\begin{equation}
\ln[L/(2\pi a)]=E/(2T^*)+\tfrac12\ln(T^*/D_0).
\end{equation} 
This prediction agrees with the low-noise peak positions in Fig.~\ref{fig:ordering}(f). For the thermodynamic limit, the activation term dominates, yielding a crossover condition analogous to a free-energy balance, $\Delta F_{\mathrm{eff}} =E-T^*\ln(L^2/a^2)\simeq 0$.
This is reminiscent of the competition between logarithmic energy and configurational entropy that drives vortex
unbinding at the BKT transition~\cite{kosterlitz1973ordering}.
The difference is that local vortex encircling here has a finite activation barrier $E$, so \(T^*\to0\) in the thermodynamic limit.

Finally, a standard Gaussian spin-wave analysis of the  XY model shows that
the non-conserved noise gives rise to logarithmically
divergent phase fluctuations, leading to an algebraically
decaying spin-spin correlation function~\cite{kosterlitz2016kosterlitz,drouin2022kosterlitz}. As shown in Sec.~S2, the contribution from conserved noise is a prefactor independent of $r$. Consequently, the spin-spin correlation function decays algebraically with exponent 
$\eta(T)=[D_0/(2\pi\kappa)]e^{-E/T}$.
This prediction captures the rapid suppression of $\eta(T)$ at weak noise (Fig.~\ref{fig:ordering}(e)). However, even an exponentially small positive $\eta$ precludes true LRO in thermodynamic limit.

\section{Results for additive phase-conserved noise}
As shown in Figs.~S3(a-f) and Sec.~S5, the
additive phase-conserved noise model Eq.~\eqref{eq:additive_model}
reproduces the qualitative behavior of Eq.~\eqref{Model}, including the finite-size QLRO-to-LRO crossover,
Arrhenius-activated orientational diffusion, and the
predicted scaling of the static structure factor. Both models share the same underlying mechanism of
phase slips induced by vortex encircling.

\section{Conclusion and Discussion} 
In this work, we find that phase conservation suppresses Goldstone-mode fluctuations and enhances orientational order in the two-dimensional XY model with fluctuating DM interactions. However, the crossover from QLRO to LRO shifts logarithmically toward zero noise, whereas the BKT transition survives at finite noise with increasing system size. Thus, at any sufficiently weak but nonzero noise strength, the LRO of finite systems gives way to QLRO in thermodynamic limit.

We attribute the absence of LRO to localized non-Goldstone excitations arising from the compactness of the phase variables. Specifically, a vortex-antivortex pair can encircle a single lattice site before annihilating, inducing a relative $2\pi$ phase slip and a compensating global rotation of $2\pi/N$ while preserving the total unwrapped phase. Such rare events drive Arrhenius-activated orientational diffusion and generate an effective non-conserved noise. Incorporating this effective noise into the linear field theory quantitatively accounts for the crossover in the structure factor, the exponential suppression of $\eta(T)$, and the finite-size dependence  of the crossover temperature.

Our work shows that linear perturbation theory predicts that phase-conserved noise stabilizes LRO,  but nonperturbative topological excitations destabilize it, in contrast with active crystals driven by center-of-mass-conserved noise~\cite{galliano2023two,ikeda2024harmonic,keta2025long}. Similar limitations of perturbative descriptions have been reported in constant-density flocks~\cite{besse2022metastability} and nonreciprocal XY models~\cite{popli2025ordering,dopierala2025inescapable}, where the nucleation of topological defects destabilizes the long-range ordered state despite the different microscopic mechanisms.

Could suppressing phase slips stabilize true LRO? In the KTHNY theory of two-dimensional melting~\cite{halperin1978theory,nelson1979dislocation,young1979melting}, disclinations pair into dislocations, which further bind into neutral pairs in the crystalline phase with true long-range bond-orientational order. Similarly, we expect that localized pairs of oppositely directed vortex-encircling events may cancel their contributions to global orientational diffusion and restore effective noise conservation at large scales. Other possible routes include increasing the vortex core energy~\cite{bietenholz2013topological}, imposing hard-core constraints on neighboring spins~\cite{sommers2021hard,placke2023arresting}, or introducing higher-rank symmetries~\cite{yuan2023hierarchical}.

More broadly, fluctuating interactions may enhance collective order in low-dimensional systems. A similar enhancement of phase coherence has been reported in periodically driven XY models at fixed mean coupling~\cite{desantis2026enhanced}. Temporally hyperuniform noise, linked to ergodicity breaking in noninteracting spherical models~\cite{ikeda2025interaction}, also merits investigation. A renormalization-group theory incorporating localized phase slips could clarify how phase compactness, conservation laws, and nonperturbative excitations jointly govern the stability of LRO in nonequilibrium systems~\cite{sieberer2016lattice,wachtel2016electrodynamic,diessel2025stabilization,huang2026far}.

\vspace{1em}
\noindent\textit{Note added--}
{
The main findings of this work were documented in the doctoral thesis of Z.Q.L., entitled \textit{Research of Synchronization Dynamics and Nonequilibrium Fluctuation Phenomena in Active Matters}, which was archived on June 17, 2026, at the National Library of China and the Nanjing University Library. While finalizing the present manuscript, we became aware of a preprint~\cite{maire2026quasi} reporting the same main conclusions in an XY model with conserved
noise.}

\begin{acknowledgments}
 This work is supported by  the Fundamental and Interdisciplinary Disciplines Breakthrough Plan of the Ministry of Education of China (No.~JYB2025XDXM502), the National Natural Science Foundation of China (No.~12275127, 12674263),  the Natural Science Foundation of Jiangsu Province (No.~BK20250058, No.~BK20233001), Program for Innovative Talents and Entrepreneur in Jiangsu, the Fundamental Research Funds for the Central Universities (KG202501), the Innovation Program for Quantum Science and Technology (No.~2024ZD0300101). The simulations are performed on the High-Performance Computing Center of Collaborative Innovation Center of Advanced Microstructures, the High-Performance Computing Center (HPCC) of Nanjing University. 
\end{acknowledgments}
\appendix

\bibliographystyle{nature}
\bibliography{manuscript}

% Supplemental Material. Finish the two-column bibliography first.
\onecolumngrid
\clearpage % Remove only this line to allow a same-page start.
\newcounter{smsection}
\renewcommand{\thesmsection}{S\arabic{smsection}}

\newcommand{\SMsection}[1]{%
  \refstepcounter{smsection}%
  \section*{\thesmsection.\quad #1}%
}

\setcounter{figure}{0}
\setcounter{equation}{0}
\renewcommand{\thefigure}{S\arabic{figure}}
\renewcommand{\theequation}{S\arabic{equation}}

% Unique hyperlink targets after resetting the counters.
\renewcommand{\theHfigure}{SI.\arabic{figure}}
\renewcommand{\theHequation}{SI.\arabic{equation}}

\begin{center}
{\large\bfseries Supplemental Material for\\[3pt]
Topological Phase Slips Destroy Long-Range Order in an XY Model\\
with Phase-Conserved Noise\par}
\bigskip
Zhu-Qin Li$^{1,2}$, Yu-Qiang Ma$^{1,2,3,4,*}$, and Qun-Li Lei$^{1,2,3,\dagger}$\par
\smallskip
{\small\itshape
$^{1}$National Laboratory of Solid State Microstructures, Nanjing University, Nanjing 210093, China\\
$^{2}$Collaborative Innovation Center of Advanced Microstructures and School of Physics, Nanjing University, Nanjing 210093, China\\
$^{3}$Jiangsu Physical Science Research Center, Nanjing 210093, China\\
$^{4}$Hefei National Laboratory, Shanghai 201315, China\par}
\smallskip
{\footnotesize $^{*}$\href{mailto:myqiang@nju.edu.cn}{myqiang@nju.edu.cn}
\qquad $^{\dagger}$\href{mailto:lql@nju.edu.cn}{lql@nju.edu.cn}\par}
\end{center}

\SMsection{Simulation details}
\label{app:simulation}

Simulations are performed on a two-dimensional square
lattice of linear size $L$ and lattice spacing $a$
with periodic boundary conditions. The total number
of spins is $N=(L/a)^2$. We choose the units of length,
energy, and time as $a$, $J$, and $\tau=J^{-1}$,
respectively. Introducing the dimensionless variables
$t'=t/\tau$ and $T'=T/J$, the equation of motion
(Eq.~\eqref{Model} of the main text) can be written in
dimensionless form as
\begin{equation}
\frac{\partial\theta_i}{\partial t'}
=\sum_{j\in\mathcal N(i)}
\left[
\sin(\theta_j-\theta_i)
+\sqrt{2T'}\,\eta'_{ij}(t')
\cos(\theta_j-\theta_i)
\right],
\end{equation}
where $\eta'_{ij}(t')=\sqrt{\tau}\,\eta_{ij}(t)$
is the dimensionless Gaussian white noise satisfying
$\eta'_{ij}=-\eta'_{ji}$ and
$\langle\eta'_{ij}(t')\eta'_{kl}(s')\rangle
=(\delta_{ik}\delta_{jl}-\delta_{il}\delta_{jk})
\delta(t'-s')$.

We use the Euler--Maruyama method to integrate the
equation of motion with a time
step $\Delta t=0.01\tau$. All simulations start
from a fully ordered configuration with
$\theta_i=0$ for all spins. The system evolves for
at least $10^5\tau$ to reach a steady state before
sampling.

\SMsection{Orientational correlation function}\label{app:correlation}%
For a Gaussian phase field, the equal-time orientational correlation
is
\begin{align}
g(\mathbf r)
=\left\langle\cos[\theta(\mathbf r)-\theta(\mathbf 0)]\right\rangle=\exp\!\left[
-\frac12\left\langle[\theta(\mathbf r)-\theta(\mathbf 0)]^2\right\rangle
\right].
\end{align}
Expressing the phase-difference variance in terms of the continuum
spectrum in Eq.~\eqref{eq:two-noise-spectrum} of the main text gives
\begin{align}
-\ln g(\mathbf r)
&=\int_{|\mathbf q|<\Lambda}\frac{\mathrm d^2q}{(2\pi)^2}
  [1-\cos(\mathbf q\cdot\mathbf r)]S_\theta(q) \nonumber\\
&= \frac{T}{2\pi\kappa} \int_0^\Lambda \mathrm dq\,
  q[1-\mathrm J_0(qr)] +\frac{D(T)}{2\pi\kappa}\int_0^\Lambda
  \frac{\mathrm dq}{q}[1-\mathrm J_0(qr)].
\label{eq:si-gaussian-correlation}
\end{align}
Here $\Lambda\sim a^{-1}$ is a short-distance wavenumber cutoff and
$\mathrm J_0$ is the zeroth-order Bessel function.

\begin{figure}[!ht]
\centering
\includegraphics[width=0.85\linewidth]{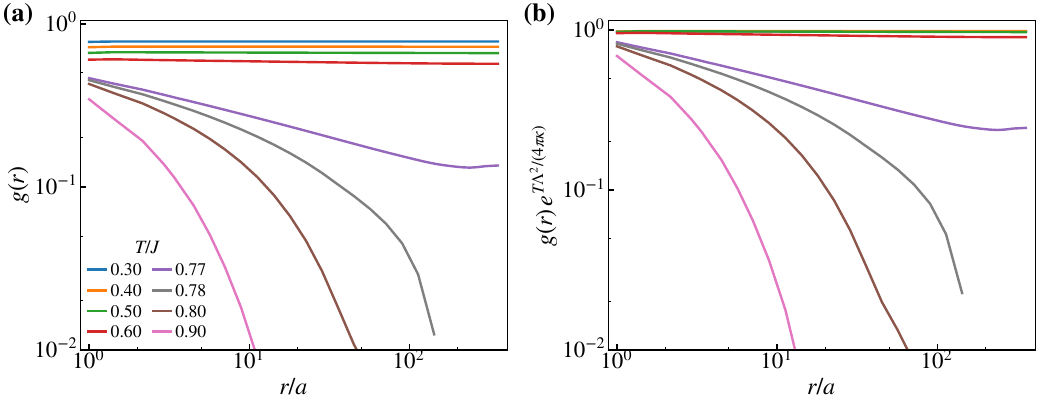}
\caption{Orientational correlation functions at different
noise strengths. (a) Original correlation function $g(r)$.
(b) Rescaled correlation function
$g(r)\exp[T\Lambda^2/(4\pi\kappa)]$.
The approximate collapse of the low-temperature curves
near unity supports the predicted correlation prefactor.}
\label{fig:correlation}
\end{figure}

For $a\ll r\ll L$, the conserved contribution can be evaluated
using the identity $\mathrm d[x\mathrm J_1(x)]/\mathrm dx
=x\mathrm J_0(x)$, yielding
\begin{equation}
\frac{T}{2\pi\kappa}\int_0^\Lambda
q\,\mathrm dq[1-\mathrm J_0(qr)] =\frac{T}{2\pi\kappa}
\left[\frac{\Lambda^2}{2}
-\frac{\Lambda}{r}\mathrm J_1(\Lambda r)\right],
\end{equation}
where $\mathrm J_1(x)$ is the first-order Bessel function.
Using the large-argument asymptotic form
\begin{equation}
\mathrm J_\nu(x)\simeq
\sqrt{\frac{2}{\pi x}}
\cos\left(x-\frac{\nu\pi}{2}-\frac{\pi}{4}\right),
\qquad x\gg1,
\end{equation}
we find that the oscillatory correction decays as $r^{-3/2}$.
Meanwhile, the nonconserved contribution exhibits a
logarithmic dependence on distance~\cite{goldenfeld2018lectures,kosterlitz2016kosterlitz,drouin2022kosterlitz},
\begin{equation}
\int_0^\Lambda\frac{\mathrm dq}{q}
[1-\mathrm J_0(qr)]
\simeq \ln\left(\frac{\Lambda r}{2}\right).
\end{equation}
Combining the two contributions, we obtain the
asymptotic form of the orientational correlation function
for $a\ll r\ll L$,
\begin{equation}
g(r)\simeq
e^{-\frac{T\Lambda^2}{4\pi\kappa}}
\left(\Lambda r \right)^{-\eta(T)},
\label{eq:correlation_asymptotic}
\end{equation}
where $\Lambda = \pi/a$ and the algebraic
decay exponent $\eta(T)$ is discussed in the main text
(Fig.~2(e)). As shown in Fig.~\ref{fig:correlation}(a), the correlation
function exhibits a pronounced temperature dependence
even at low temperatures, where the algebraic decay
exponent is exponentially small. Rescaling $g(r)$ by
$e^{T\Lambda^2/(4\pi\kappa)}$ brings the low-temperature
curves close to unity over a broad range of distances
(Fig.~\ref{fig:correlation}(b)), confirming that the
Gaussian theory captures the temperature dependence
of the correlation prefactor in the weak-noise regime.

\SMsection{Geometry of the order parameter space}\label{app:geometry}%

In this section, we derive the geometric constraint on
the complex order parameter imposed by phase conservation. Phase conservation requires
$\sum_i\theta_i=N\theta_0+2k\pi$, where $\theta_0$
is the initial mean unwrapped phase and $k\in\mathbb Z$.
For a perfectly aligned configuration, $\Theta=\theta_j$
for all $j$, we thus obtain
\begin{equation}
\Theta=\theta_0+\frac{2k\pi}{N}.
\end{equation} 
We can immediately see that phase conservation reduces the continuous rotational degeneracy of the perfectly ordered configurations to an
$N$-fold discrete rotational degeneracy, analogous to that
of the $N$-state clock model~\cite{lapilli2006universality,baek2009true}.

To determine the boundary of the accessible order parameter
space, we consider infinitesimal variations of the microscopic
phases satisfying $\sum_j\mathrm d\theta_j=0$. The corresponding
variation of the complex order parameter is
\begin{equation}
\mathrm dZ=\frac{i}{N}
\sum_{j=1}^{N}e^{i\theta_j}\mathrm d\theta_j.
\end{equation}
Eliminating $\mathrm d\theta_N$ through the conservation
constraint ($
\mathrm d\theta_N=-\sum_{j=1}^{N-1}\mathrm d\theta_j$) yields
\begin{equation}
\mathrm dZ=\frac{i}{N}\sum_{j=1}^{N-1}
\left(e^{i\theta_j}-e^{i\theta_N}\right)
\mathrm d\theta_j.
\end{equation}
Physically, any infinitesimal variation preserving the total
phase can be decomposed into $N-1$ independent pairwise
rotations. At a boundary point, infinitesimal displacements of $Z$
are restricted in direction. Therefore, all vectors
$e^{i\theta_j}-e^{i\theta_N}$ must be collinear. Otherwise,
any two nonparallel vectors would allow $Z$ to move in
arbitrary directions, making it an interior point.
Since a straight line intersects the unit circle at no
more than two points, a boundary configuration can contain
at most two distinct spin orientations.

Suppose that $n$ spins have orientation $\alpha$ and
the remaining $N-n$ spins have orientation $\beta$.
The corresponding magnetization satisfies
\begin{equation}
M^2=1-\frac{2n(N-n)}{N^2}
[1-\cos(\alpha-\beta)].
\end{equation}
For a given angular separation $\Delta=\alpha-\beta$,
the magnetization is maximized when $n=1$ or $n=N-1$.
Physically, the system retains maximal coherence when
$N-1$ spins remain aligned while a single spin
accommodates the compensating rotation required by
phase conservation. Such configurations trace the
boundary of the complex order parameter space,
\begin{equation}
\gamma(\phi)=e^{i\theta_0}
\left[\frac{N-1}{N}e^{i\phi}
+\frac{1}{N}e^{-i(N-1)\phi}\right],
\end{equation}
which describes an $N$-cusped hypocycloid.
A rigorous derivation follows from the trace
figure of $SU(N)$~\cite{kaiser2006mean,cooper2007almost}.

\begin{figure}[!ht]
\centering
\includegraphics[width=1.0\linewidth]{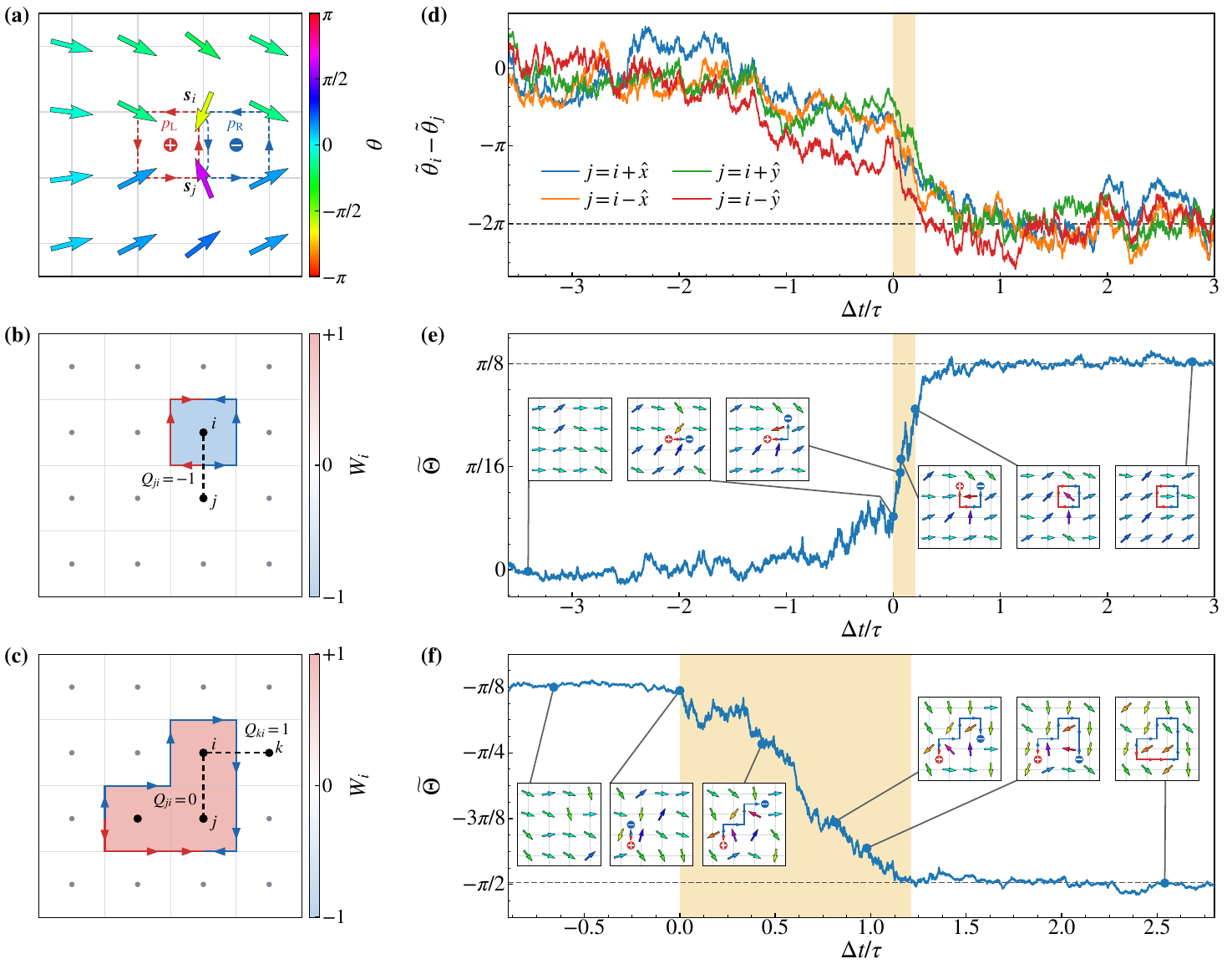}
\caption{Topological defects, vortex encircling, and phase
slips. (a) Identification of a vortex ($+1$) and an
antivortex ($-1$) on adjacent dual lattices $p_L$ and $p_R$
by counterclockwise integration (dashed arrows). Spin
colors indicate the phase $\theta$.
(b,c) Vortex (red) and antivortex (blue) trajectories
obtained by tracking topological defects in simulations,
encircling one and three lattice sites, respectively.
Background colors indicate the net encircling numbers
$W_i$ calculated by Eq.~\eqref{eq:encircling}.
Black dashed line denotes selected directed bonds $j \to i$, with the corresponding charge transfers $Q_{ji}$ calculated by Eq.~\eqref{eq:charge_transfer}.
Gray dots represent lattice sites, with spin
orientations omitted for clarity.
(d) Time evolution of the unwrapped phase differences
between the enclosed spin $i$ and its four nearest neighbors during the vortex-encircling event in a single lattice shown in (b).
(e,f) Time evolution of the global orientation
$\widetilde{\Theta}$ for $N=16$ during vortex-encircling
events involving one (e) and three (f) lattice sites,
corresponding to (b) and (c), respectively.
Insets show representative spin configurations and
topological defect trajectories. The spin configurations
in (e) are the same as those in Fig.~3(f) of the main text.
The shaded regions in (d--f) indicate the duration of
the vortex-encircling events, and horizontal dashed lines
denote the theoretically predicted final values.
Simulations are performed at $T=0.335J$ in (b,d,e)
and $T=0.7J$ in (c,f).}
\label{fig:slip}
\end{figure}

\SMsection{Topological defects and phase slips}
\label{app:defects}
\noindent\textbf{Definition of topological defects.} To identify topological defects, we calculate the winding number
of the spin orientations along a closed path traversing the four
vertices of each dual lattice $p$ counterclockwise, as indicated
by the dashed arrows in Fig.~\ref{fig:slip}(a).
For each directed bond $j\to i$ along the path, the principal
phase difference $\alpha_{ji}\in(-\pi,\pi]$ is defined as
\begin{equation}
\alpha_{ji}=\theta_i-\theta_j+
\begin{cases}
0, & -\pi<\theta_i-\theta_j\leq\pi,\\
2\pi, & \theta_i-\theta_j\leq-\pi,\\
-2\pi, & \theta_i-\theta_j>\pi.
\end{cases}
\end{equation}
The topological charge associated with dual lattice $p$ is then
given by
\begin{equation}
q_p=\frac{1}{2\pi}
\sum_{(j\to i)\in\partial p}\alpha_{ji}\in\mathbb Z.
\label{eq:plaquette_charge}
\end{equation}
A cumulative phase change of $+2\pi$ ($-2\pi$) identifies
a vortex (antivortex) with topological charge $+1$ ($-1$)
at the center of dual lattice.

\noindent\textbf{Vortex encircling and phase slips.}
We first establish the relation between vortex motion
and relative phase slips across a bond. Consider two
neighboring spins $j$ and $i$ with an unwrapped phase
difference $\phi_{ji}=\tilde\theta_i-\tilde\theta_j$
and its principal value
$\alpha_{ji}$. As $\phi_{ji}$ continuously decreases across an odd
multiple of $\pi$, $\alpha_{ji}$ jumps from $-\pi$
to $\pi$. According to Eq.~\eqref{eq:plaquette_charge},
this discontinuity changes the topological charges of
the two adjacent dual lattices (Fig.~\ref{fig:slip}(a)) by
\begin{equation}
\delta q_{p_L}=+1,\qquad \delta q_{p_R}=-1,
\end{equation}
corresponding to a unit topological charge transferred
from $p_R$ to $p_L$. Thus, the net topological
charge transferred across the directed bond $j\to i$
during a time interval $[0,t]$ is
\begin{equation}
Q_{ji}=\frac{1}{2\pi}
\left[\Delta(\tilde\theta_i-\tilde\theta_j)
-\Delta\alpha_{ji}\right],
\label{eq:charge_transfer}
\end{equation}
where $\Delta$ denotes the difference between the
final and initial values.

We now consider localized vortex-antivortex pairs
that are created and subsequently annihilated,
leaving no residual defects. As illustrated in
Figs.~\ref{fig:slip}(b,c), the vortex trajectory
and the reversed antivortex trajectory form a closed
topological current loop $\mathcal C$.
Its net encircling number about lattice site $i$ is
\begin{equation}
W_i=\frac{1}{2\pi}\oint_{\mathcal C}
\mathrm{d}\arg(\mathbf R-\mathbf r_i),
\label{eq:encircling}
\end{equation}
where $\mathbf R$ is the position along the loop
and $\arg(\mathbf R-\mathbf r_i)$ is the polar angle
relative to site $i$. A counterclockwise loop around site $i$ crosses the
bond $j\to i$ from left to right, whereas a
counterclockwise loop around site $j$ crosses it
from right to left.
It follows that
\begin{equation}
Q_{ji}=W_i-W_j.
\label{eq:charge_encircling}
\end{equation} 
As shown in Figs.~\ref{fig:slip}(b,c), the independently measured $Q_{ji}$ and $W_i$ in the simulation strictly satisfy Eq.~\eqref{eq:charge_encircling}. Combining Eqs.~\eqref{eq:charge_transfer}
and~\eqref{eq:charge_encircling}, we obtain
\begin{equation}
\Delta(\tilde{\theta}_i-\tilde{\theta}_j)
=\Delta\alpha_{ji}+2\pi(W_i-W_j).
\label{eq:winding_slip}
\end{equation}
Thus, in addition to the change in the principal
phase difference $\Delta\alpha_{ji}$, the relative
phase change between neighboring spins receives a
quantized contribution from the topological current.

For the clockwise encircling event in
Fig.~\ref{fig:slip}(b), $W_i=-1$ and $W_j=0$
for all $j\in\mathcal N(i)$, resulting in a clockwise
$2\pi$ phase slip of spin $i$ relative to its neighbors.
This prediction is confirmed in Fig.~\ref{fig:slip}(d),
where the unwrapped phase differences between the
enclosed spin and its four nearest neighbors all
decrease by approximately $2\pi$ following the
encircling event. As illustrated in Fig.~\ref{fig:slip}(c), a current
loop enclosing $m$ lattice sites can be decomposed
into $m$ identically oriented elementary loops,
since oppositely directed currents along shared
interior edges cancel. Each elementary loop contributes
a $2\pi$ phase slip, yielding a total phase slip
relative to the exterior of
\begin{equation}
\Delta\Phi_{\mathrm{slip}}
=2\pi\sum_{i\in V}W_i=2\pi\sigma m,
\end{equation}
where $\sigma=+1$ ($-1$) denotes counterclockwise
(clockwise) circulation.

\medskip
\noindent\textbf{Global orientational displacement.}
To determine the resulting global rotation, we
decompose the unwrapped phase change into a
topological contribution and a smooth contribution,
\begin{equation}
\Delta\tilde{\theta}_i=2\pi W_i+u_i,
\end{equation}
where $u_i-u_j=\Delta\alpha_{ji}$ according to
Eq.~\eqref{eq:winding_slip}. Conservation of the
total unwrapped phase requires
\begin{equation}
\sum_i\Delta\tilde{\theta}_i
=2\pi\sum_i W_i+\sum_i u_i=0.
\end{equation}
Following diffusive relaxation, the compensating
phase shift becomes approximately uniform throughout
the system, giving
\begin{equation}
u_i\simeq\bar u
=-\frac{2\pi}{N}\sum_i W_i.
\end{equation}
Since $e^{2\pi\mathrm{i}W_i}=1$, the complex order
parameter satisfies
\begin{equation}
Z(t)=\frac{1}{N}\sum_i
e^{\mathrm{i}[\tilde{\theta}_i(0)+2\pi W_i+u_i]}\simeq e^{\mathrm{i}\bar u}Z(0).
\end{equation}
Consequently, a simple topological current loop
enclosing $m$ lattice sites induces a global
orientational displacement
\begin{equation}
\Delta\widetilde{\Theta}
\simeq-\frac{2\pi}{N}\sum_i W_i
=-\frac{2\pi\sigma m}{N}.
\label{eq:global_rotation}
\end{equation}
As shown in Figs.~\ref{fig:slip}(e,f), clockwise
encircling of one lattice site and counterclockwise
encircling of three lattice sites in a system of
$N=16$ spins induce global rotations of approximately
$2\pi/N=\pi/8$ and $-6\pi/N=-3\pi/8$, respectively,
in agreement with Eq.~\eqref{eq:global_rotation}.

\begin{figure}[!htbp]
\centering
\includegraphics[width=\textwidth]{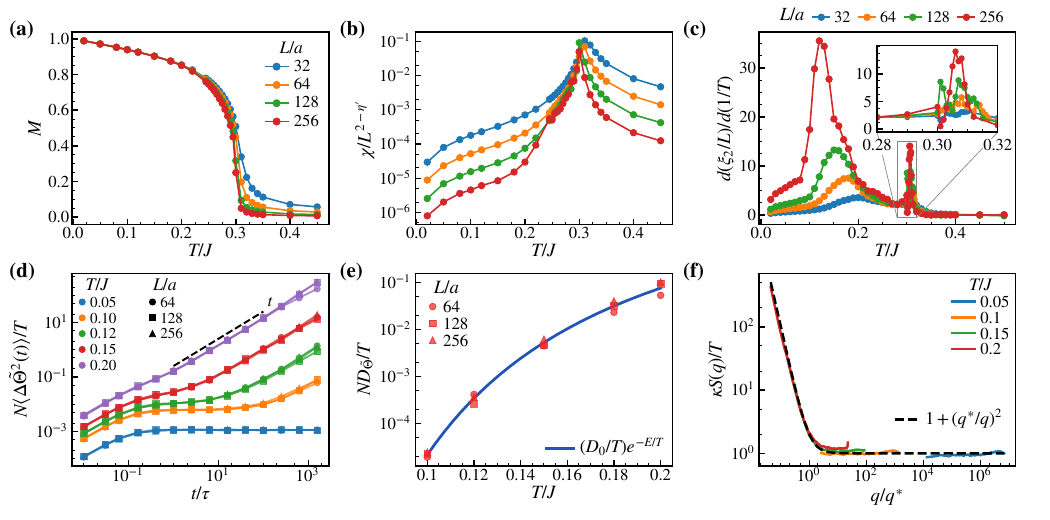}
\caption{Ordering transition, orientational dynamics, and
static structure factor of the XY model with additive
phase-conserved noise.
(a,b) Mean magnetization $\langle M\rangle$ (a) and rescaled
susceptibility $\chi/L^{2-\eta'}$ (b) as functions of noise
strength $T$ for different system sizes, with $\eta'=1/4$.
(c) Derivative of the reduced second-moment correlation length
$\xi_2/L$ with respect to $1/T$. The inset shows an enlarged
view of the BKT peak at higher noise strength.
(d) Rescaled mean-square angular displacement (MSAD) of the global
order parameter. Colors and symbols represent different noise
strengths and system sizes, respectively. The dashed line
indicates diffusive scaling $\sim t$.
(e) Rescaled orientational diffusion coefficient
$ND_{\widetilde{\Theta}}/T$ as a function of noise strength.
The blue curve is an Arrhenius fit with $E=1.774J$ and
$D_0=108.64J$.
(f) Rescaled static spin structure factor for different
noise strengths. The dashed line denotes the theoretical
prediction $1+(q^*/q)^2$, with a fitted stiffness
$\kappa=0.9J$.}
\label{fig:additive}
\end{figure}

\SMsection{XY model with additive phase-conserved noise}
\label{app:additive}

To isolate the role of the multiplicative noise arising from the
fluctuating DM interaction, we consider the XY model with
additive phase-conserved noise described by Eq.~\eqref{eq:additive_model} of the main text.

As shown in Figs.~\ref{fig:additive}(a,b), the mean
magnetization increases rapidly as the noise strength decreases,
while the susceptibility exhibits a pronounced peak.
The finite-size behavior of the susceptibility is consistent
with a BKT transition at $T_{\mathrm{BKT}}\simeq0.307J$,
substantially lower than that of the multiplicative model
($T_{\mathrm{BKT}}\simeq0.756J$). At low noise strengths,
the magnetization and susceptibility also exhibit a remarkably weak size dependence. As in the multiplicative model (Eq.~\eqref{Model} of the main text), the derivative of the reduced
second-moment correlation length $\xi_2/L$ with respect to
$1/T$ also exhibits two distinct peaks
(Fig.~\ref{fig:additive}(c)). Overall, the additive conserved noise model preserves the BKT phase transition at high noise and the LRO-to-QLRO crossover at low noise.

The global orientation also exhibits pronounced caging. As shown in Fig.~\ref{fig:additive}(d),
the MSAD develops a plateau as the noise strength decreases. Diffusive behavior resumes at sufficiently long times and exhibits an Arrhenius dependence on the noise strength
(Fig.~\ref{fig:additive}(e)), $D_{\widetilde{\Theta}}(T)
=\frac{D_0}{N}\exp\left(-\frac{E}{T}\right)$, with a fitted activation barrier $E\simeq1.774J$ and a
prefactor $D_0\simeq108.64J$. The activation barrier is
substantially lower than that of the multiplicative model
($E\simeq4.98J$), suggesting that the multiplicative nature
of the fluctuating DM interaction suppresses localized
phase-slip excitations. As shown in
Fig.~\ref{fig:additive}(f), the rescaled structure factors
at different noise strengths also collapse onto the theoretical
curve (Eq.~\eqref{eq:two-noise-spectrum} of the main text)
with a fitted stiffness $\kappa\simeq0.9J$.

These results demonstrate that the finite-size crossover,
orientational caging, and recovery of long-wavelength
fluctuations persist in the absence of multiplicative noise.
The multiplicative nature of the fluctuating DM interaction
enhances both the effective activation barrier and the
stiffness, thereby suppressing orientational fluctuations
and shifting the BKT transition to a higher noise strength.
The underlying physical mechanism is common to both models
and originates from the interplay between phase conservation
and phase compactness.

\end{document}